\pdfoutput=1
\documentclass[journal]{IEEEtran}

\usepackage[T1]{fontenc}
\usepackage[nocompress]{cite}
\usepackage{amsmath,amssymb}
\usepackage{graphicx}
\usepackage{booktabs}
\usepackage{tabularx}
\usepackage{xcolor}
\usepackage{tikz}
\usetikzlibrary{arrows.meta,positioning,calc}
\usepackage[hidelinks]{hyperref}
\usepackage{url}

\graphicspath{{figures/}}

\newcommand{\bpm}{\,BPM}
\newcommand{\wga}{WFPV-GA}
\newcommand{\whmm}{WFPV-HMM}
\newcommand{\pmv}[2]{#1\,$\pm$\,#2}

\definecolor{coreg}{HTML}{6B7280}
\definecolor{gablue}{HTML}{2A78D6}
\definecolor{rporange}{HTML}{EE7733}

\begin{document}

\title{Gait-Aware Signal Processing Approach to Wrist PPG Heart Rate Estimation with Per-Second Confidence}

\author{Mahdi Pirayesh Shirazi Nejad, MohammadNavid Tarighat, Ning Miao,\\ Zequan Liang, Edwin Kay, and Houman Homayoun%
\thanks{M. Pirayesh Shirazi Nejad, M. Tarighat, N. Miao, E. Kay and H. Homayoun are with the Department of Electrical and Computer Engineering, University of California, Davis, Davis, CA, U.S.A.}%
\thanks{Z. Liang is with the Department of Computer Science, University of California, Davis, Davis, CA, U.S.A.}%
\thanks{Corresponding author: Mahdi Pirayesh Shirazi Nejad (email: pirayesh@ucdavis.edu; mahdipirayesh97@gmail.com).}}

\markboth{}{}

\maketitle

\begin{abstract}
Wrist photoplethysmography (PPG) gives a reliable heart rate (HR) at rest, but it often fails during walking and running, when arm swing and foot strikes produce optical components close to the cardiac frequency. Most estimators also never indicate when a value is likely to be wrong. We present \wga{}, which needs no training data and extends the Wiener filter and phase vocoder (WFPV) method with a gait module that detects walking from the accelerometer, cancels the PPG components locked to the gait phase, and tracks HR with a hidden Markov model whose prior lets HR rise faster than it falls. The posterior of this model gives a confidence every second, and \wga{} reports a value only when it passes the WFPV rejection gate and its confidence is at least 0.5. One parameter setting, designed on 11 GalaxyPPG participants, was tested against ECG on 12 unseen GalaxyPPG participants, the IEEE Signal Processing Cup 2015 training and test sets, and PPG-DaLiA, giving mean absolute errors of 2.19, 2.05, 2.47 and 5.06\bpm{} with 81\%, 94\%, 63\% and 67\% of windows reported. On seconds where both reported, \wga{} was more accurate than the Samsung Galaxy Watch's own HR for all 12 test participants (1.68 vs.\ 3.22\bpm{}), and on the treadmill it gave a value within 10\bpm{} of the ECG in 66\% of seconds against 26\% for the watch. On PPG-DaLiA it was more accurate than the Empatica E4's own HR on the same windows for 14 of 15 participants (5.06 vs.\ 9.14\bpm{}), and 88\% of its values were within 10\bpm{} of the ECG, against 69\% for the E4.
\end{abstract}


\section{Introduction}
\IEEEPARstart{H}{eart} rate (HR) from wrist photoplethysmography (PPG) is now a standard feature of smartwatches and fitness bands. The optical signal follows the pulsatile change in blood volume under the sensor, and at rest its strongest spectral line sits at the heart rate~\cite{allen2007ppg}. Once the wearer moves, the same sensor also picks up changes in how the sensor couples to the skin and movement of blood in the tissue. These motion components are often larger than the pulse itself~\cite{zhang2015troika,zhang2015joss}, and physical activity is the main reason wearable HR goes wrong~\cite{bent2020inaccuracy}. Unfortunately, activity is also when athletes, patients in rehabilitation and fitness users care most about the number on the screen.

Walking and running are a particularly hard case. The arm swings once per stride and the body decelerates at every foot strike, so the PPG is modulated at the step rate, at half the step rate and at their multiples. These lines usually fall within 10 to 20\bpm{} of the heart rate and cross it as the pace changes. A spectral tracker then has several plausible peaks to choose from and often follows a gait line instead of the heartbeat. Most published methods use the accelerometer spectrum as their estimate of the motion component~\cite{zhang2015troika,zhang2015joss,salehizadeh2016spama,temko2017wfpv}. That works when the accelerometer sees the motion that disturbs the optics. On the treadmill sessions of GalaxyPPG~\cite{park2025galaxyppg}, however, we found that the arm swing line is weak in the acceleration and strong in the PPG. WFPV~\cite{temko2017wfpv}, a well known and accurate estimator, stayed within 5\bpm{} of the arm swing frequency in about half of all jogging and running seconds.

A second problem is that most estimators never say when they are wrong. Published methods are ranked by their mean absolute error (MAE) over all windows, and commercial devices either report all the time or withhold values by rules that are not disclosed. For the GalaxyPPG participants we used for testing, the HR computed by the Samsung Galaxy Watch~5 was available for only 37\% of treadmill seconds, and for 2\% of running seconds. Uncertainty aware estimators have appeared recently~\cite{bieri2023beliefppg,kechris2024kidppg}, but they are deep networks that need labelled training data and may not transfer to another device.

In this paper we extend WFPV with a gait module and use the posterior of the module's tracker to decide, each second, whether to report. We call the result \wga{}. Our contributions are as follows.
\begin{enumerate}
  \item A gait module that cancels the PPG components locked to the gait phase, with a separate notch width for each harmonic, and tracks HR with a hidden Markov model (HMM) whose transition prior lets HR rise faster than it falls during exercise. Outside gait the estimator behaves like WFPV.
  \item A confidence computed from the HMM posterior every second, and a reporting rule with a single threshold that combines this confidence with the WFPV rejection gate. We show that the two catch different kinds of error.
  \item An evaluation built to measure generalization: one parameter setting designed on 11 participants of one dataset and tested on unseen participants and on two other datasets recorded with other devices. We compare the final model directly with the HR computed by the Galaxy Watch~5 and the Empatica E4 on the same seconds and windows, and with published methods.
\end{enumerate}
Throughout the paper, \wga{} means the final model, including its rejection, and every error is given together with the share of windows it reports. Variants without rejection or without the gait module appear only in one table that compares them with the final model. The code, the outputs for every window and the scripts that reproduce every number are released with the paper.

\section{Related Work}\label{sec:related}

\subsection{Signal Processing Methods}
The IEEE Signal Processing Cup 2015 (SPC) gave the field its first common benchmark: 12 recordings of treadmill walking and running and 10 recordings of arm exercise, each with a chest ECG reference~\cite{zhang2015troika,zhang2015joss}. TROIKA decomposed the PPG by singular spectrum analysis, removed components at accelerometer frequencies and tracked the remaining spectral peaks~\cite{zhang2015troika}. JOSS reconstructed the PPG and acceleration spectra jointly so that motion peaks could be found and removed~\cite{zhang2015joss}. SpaMa compared the power spectra of the two signals and discarded matching peaks~\cite{salehizadeh2016spama}, Sch\"ack \emph{et al.} combined correlation and spectral analysis at a very low computational cost~\cite{schack2017efficient}, and CurToSS traced the HR curve through sparse spectra~\cite{zhou2020curtoss}. WFPV uses the accelerometer spectrum as the noise estimate of a Wiener filter and refines the selected frequency with a phase vocoder~\cite{temko2017wfpv,flanagan1966phasevocoder}. It reported 1.02 and 2.95\bpm{} on the SPC training and test sets. Adaptive filtering is the other classical route~\cite{widrow1975anc}. TAPIR cancels motion with a least mean squares (LMS) filter driven by the three accelerometer axes and tracks peaks in the time domain~\cite{huang2020tapir}, and Crepaldi \emph{et al.} recently argued for a single parameter setting across datasets, since reference data are not available in the field~\cite{crepaldi2025stability}. We share that view.

Most of these methods were tuned on the SPC recordings themselves. When Reiss \emph{et al.} chose SpaMa's parameters by cross validation instead, its error on the SPC training set rose from 1.33 to 13.1\bpm{}, and on the larger PPG-DaLiA dataset SpaMa and the method of Sch\"ack \emph{et al.} gave 15.56 and 20.45\bpm{}~\cite{reiss2019deepppg}. The public WFPV code gave 10.7\bpm{} on PPG-DaLiA~\cite{huang2020tapir}.

\subsection{Deep Learning}
Reiss \emph{et al.} released PPG-DaLiA together with a convolutional network that reached 7.65\bpm{} when each participant was left out in turn~\cite{reiss2019deepppg}. Later models improved on this considerably, using a multi headed convolutional LSTM~\cite{wilkosz2021mhconvlstm}, temporal convolutional networks small enough for a microcontroller~\cite{burrello2021qppg}, attention between PPG and acceleration~\cite{kasnesis2022pulse}, pretraining with augmentation~\cite{benfenati2025enhanceppg} and denoising autoencoders trained on clean PPG~\cite{jain2023spear}. These models are clearly more accurate than signal processing methods on PPG-DaLiA. They need labelled data, though, and on the SPC test set, where every recording contains different arm exercises, the error of the original Deep PPG model was 16.5\bpm{}~\cite{reiss2019deepppg}.

\subsection{Uncertainty and Selective Reporting}
BeliefPPG predicts a distribution over HR classes and smooths it with belief propagation in an HMM~\cite{bieri2023beliefppg}. Its error fell by about 15\% when the 5\% least certain windows were dropped. KID-PPG adds an adaptive filter on the accelerometer before a probabilistic network and discards windows it does not trust~\cite{kechris2024kidppg}. Its headline error of 2.85\bpm{} on PPG-DaLiA is measured on the 84\% of windows it keeps, while the same model without rejection gives 3.70\bpm{}. The idea of accepting only confident predictions, and of measuring the error of what is accepted against the share accepted, comes from selective prediction~\cite{chow1970reject,elyaniv2010selective,geifman2017selective}. The agreement between stated and observed confidence is assessed by calibration analysis~\cite{naeini2015ece,guo2017calibration}. As far as we know, no signal processing HR estimator exposes a probability that its own output is correct.

\section{Method}\label{sec:method}

\subsection{Why Spectral Tracking Fails During Gait}\label{sec:analysis}
We first looked closely at why WFPV fails on the treadmill, using the GalaxyPPG design participants and the chest ECG. During jogging and running, the strongest PPG lines sat at the arm swing frequency, which is half the step rate because each arm completes one swing per stride, and at the step rate itself. In the acceleration magnitude the arm swing line carried only 15\% to 30\% of the power of the step line. A Wiener filter whose noise estimate comes from the accelerometer therefore removes the step artifact but leaves the arm swing artifact in place. The heart rate was also close to the step rate, with median distances of 11, 19 and 13\bpm{} while walking, jogging and running, and it often crossed the step rate during running, so a wide notch at the cadence would remove the heartbeat as well. Finally, the cardiac line was usually present but rarely dominant. In 74\% to 93\% of treadmill windows a spectral peak lay within 5\bpm{} of the ECG heart rate, but it was the largest peak in only 9\% to 23\% of them.

These observations set the design. The gait lines should be removed with notches that are narrow where the heart rate may be close, the artifact should be learned from the PPG rather than from the accelerometer, and the weak cardiac line should be followed over time using physiological continuity rather than peak height.

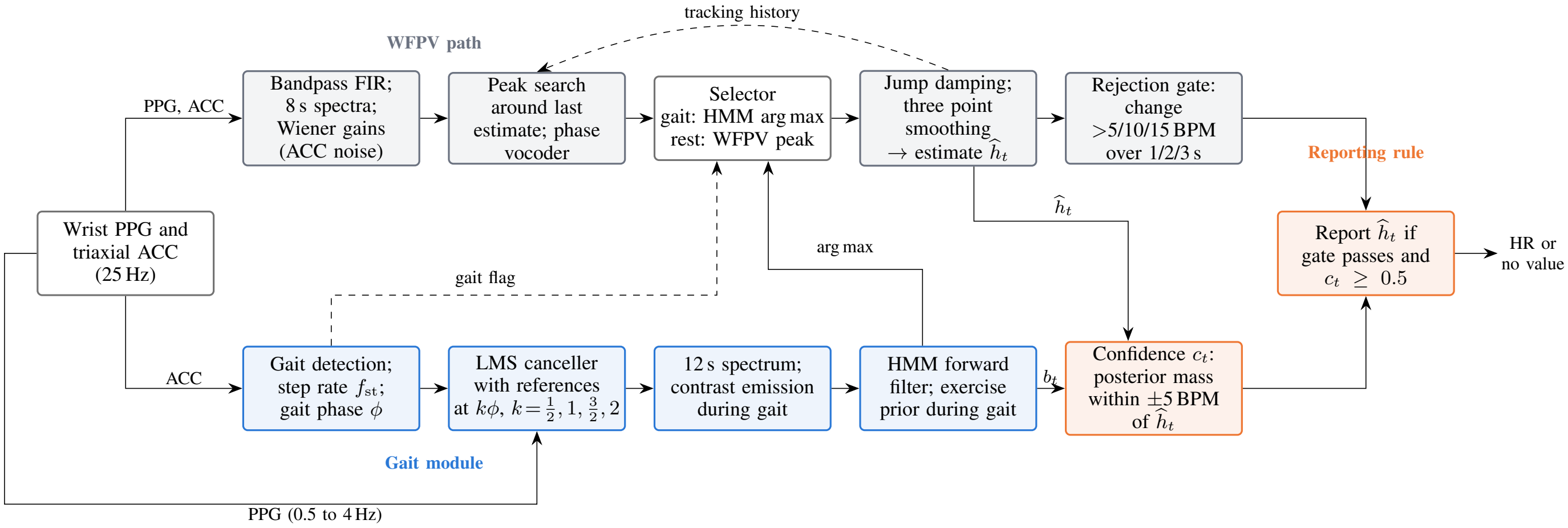
\begin{figure*}[!t]
\centering
\resizebox{\textwidth}{!}{%
\begin{tikzpicture}[font=\small, >={Stealth[length=2.2mm]},
  box/.style={draw, rounded corners=2pt, align=center, minimum height=13mm, text width=26mm, inner sep=2pt, line width=0.8pt},
  wf/.style={box, draw=coreg, fill=coreg!8},
  gm/.style={box, draw=gablue, fill=gablue!8},
  rp/.style={box, draw=rporange, fill=rporange!10},
  io/.style={box, draw=black!55, fill=white},
  lab/.style={font=\footnotesize, inner sep=1.5pt}]
  \node[io] (in) at (0,-2.1) {Wrist PPG and\\triaxial ACC\\(25\,Hz)};
  \node[wf] (w1) at (3.2,0) {Bandpass FIR;\\8\,s spectra;\\Wiener gains\\(ACC noise)};
  \node[wf] (w2) at (6.4,0) {Peak search\\around last\\estimate; phase\\vocoder};
  \node[io] (sel) at (9.6,0) {Selector\\gait: HMM arg\,max\\rest: WFPV peak};
  \node[wf] (w3) at (12.8,0) {Jump damping;\\three point\\smoothing\\$\rightarrow$ estimate $\widehat{h}_t$};
  \node[wf] (gate) at (16.0,0) {Rejection gate:\\change $>$5/10/15\,BPM\\over 1/2/3\,s};
  \node[gm] (g1) at (3.2,-4.2) {Gait detection;\\step rate $f_{\mathrm{st}}$;\\gait phase $\phi$};
  \node[gm] (g2) at (6.4,-4.2) {LMS canceller\\with references\\at $k\phi$, $k\!=\!\tfrac12,1,\tfrac32,2$};
  \node[gm] (g3) at (9.6,-4.2) {12\,s spectrum;\\contrast emission\\during gait};
  \node[gm] (g4) at (12.8,-4.2) {HMM forward\\filter; exercise\\prior during gait};
  \node[rp] (conf) at (16.0,-4.2) {Confidence $c_t$:\\posterior mass\\within $\pm$5\,BPM\\of $\widehat{h}_t$};
  \node[rp] (rule) at (19.3,-2.1) {Report $\widehat{h}_t$ if\\gate passes and\\$c_t \geq 0.5$};
  \node[lab, align=center] (out) at (21.9,-2.1) {HR or\\no value};
  \draw[->] (in.north) |- node[lab, pos=0.75, above]{PPG, ACC} (w1.west);
  \draw[->] (in.south) |- node[lab, pos=0.75, above]{ACC} (g1.west);
  \draw[->] (in.west) -- ++(-0.5,0) |- (-0.5,-6.0) -| node[lab, pos=0.25, below]{PPG (0.5 to 4\,Hz)} (g2.south);
  \draw[->] (w1) -- (w2); \draw[->] (w2) -- (sel); \draw[->] (sel) -- (w3); \draw[->] (w3) -- (gate);
  \draw[->, dashed] (w3.north) to[bend right=22] node[lab, above]{tracking history} (w2.north);
  \draw[->] (g1) -- (g2); \draw[->] (g2) -- (g3); \draw[->] (g3) -- (g4);
  \draw[->] (g4) -- node[lab, above]{$b_t$} (conf);
  \draw[->] ([xshift=-4mm]g4.north) |- (10.0,-2.35) -- ([xshift=4mm]sel.south);
  \node[lab, align=center] at (11.2,-2.05) {arg\,max};
  \draw[->, dashed] (g1.north) |- (9.2,-2.75) -- ([xshift=-4mm]sel.south);
  \node[lab] at (5.6,-2.5) {gait flag};
  \draw[->] ([xshift=4mm]w3.south) |- (15.6,-1.6) -- ([xshift=-4mm]conf.north);
  \node[lab] at (14.6,-1.35) {$\widehat{h}_t$};
  \draw[->] (gate.east) -| (rule.north);
  \draw[->] (conf.east) -| (rule.south);
  \draw[->] (rule.east) -- (out.west);
  \node[font=\footnotesize\bfseries, text=coreg] at (4.8,1.15) {WFPV path};
  \node[font=\footnotesize\bfseries, text=gablue] at (4.8,-5.35) {Gait module};
  \node[font=\footnotesize\bfseries, text=rporange] at (19.3,-0.55) {Reporting rule};
\end{tikzpicture}}
\caption{Structure of \wga{}. Grey: the WFPV path. Blue: the gait module. Orange: the confidence and the reporting rule. During gait the selector passes the HMM's most probable state into the WFPV loop, where it also enters the tracking history. Outside gait the WFPV estimate is kept and the HMM keeps tracking in parallel. In both cases the confidence is the HMM posterior mass around the final estimate.}
\label{fig:diagram}
\end{figure*}

\subsection{Overview}
\wga{} produces one estimate per second from one PPG channel and a triaxial accelerometer sampled at $f_s=25$\,Hz (Fig.~\ref{fig:diagram}). The WFPV path gives an estimate in every window. The gait module runs alongside it, detects rhythmic gait, removes the gait components from the PPG and keeps an HMM belief over HR. During gait the HMM's estimate replaces the WFPV estimate, and at all times the HMM posterior gives a confidence that decides whether the estimate is reported.

\subsection{WFPV Path and Rejection Gate}
The WFPV path is our implementation of Temko's method~\cite{temko2017wfpv}, and in this paper we call it simply WFPV. The PPG and the three accelerometer axes pass through two zero phase FIR bandpass filters (201 taps; 0.8 to 4\,Hz, then 0.4 to 4\,Hz) and are cut into 8\,s windows every second. In window $t$, $P_t(f)$ is the magnitude spectrum of the standardized PPG (1024 point FFT) and $N_t(f)$ is the mean magnitude spectrum of the three axes. Normalizing their powers to a maximum of one gives $p_t$ and $n_t$. Two Wiener gains are formed, one from the mean of the last $C=15$ PPG spectra and one from an exponential average:
\begin{align}
  c_1 &= \max\Big(0,\;\tfrac{1}{C}\textstyle\sum_{j=0}^{C-1} p_{t-j}-n_t\Big),\\
  c_2 &\leftarrow 0.9\,c_2 + 0.1\,p_t,\\
  w_i &= c_i/(c_i+n_t), \qquad i\in\{1,2\},
\end{align}
and the filtered spectrum is $S_t=P_t\,(w_1+w_2)/2$. The estimate is the largest peak of $S_t$ within $\pm d$ of the previous estimate, where $d$ is the largest change between consecutive estimates so far, kept between 5 and 40\bpm{}. The phase advance of that bin over the 1\,s hop gives a set of candidate frequencies, and the candidate closest to the spectral peak replaces it if it lies within 15\bpm{}~\cite{flanagan1966phasevocoder}. A change larger than 5\bpm{} is blended with a linear prediction from the last six estimates (weights 0.8 and 0.2), and a three point moving average gives the estimate $\widehat{h}_t$.

The rejection gate withholds an estimate that differs from the estimate 1, 2 or 3\,s earlier by more than 5, 10 or 15\bpm{}. Short runs of fewer than 10 estimates between withheld ones are withheld too. The gate looks only at past estimates.

\subsection{Gait Detection and Gait Phase}
The acceleration magnitude $a[n]$ is bandpass filtered between 0.5 and 4\,Hz. Every second we compute its 8\,s spectrum with a Hann window and a 2048 point FFT. A window counts as gait when the motion is strong, with a standard deviation of $a$ above 0.5\,m/s$^2$, and regular, with at least 30\% of the power between 70 and 220 steps/min lying within 6 steps/min of the dominant line. The dominant line, refined by parabolic interpolation, is the step frequency $f_{\mathrm{st}}$. The gait phase is the running integral of the step frequency, corrected by complex demodulation of $a$:
\begin{equation}
  \theta[n]=\frac{2\pi}{f_s}\sum_{m\le n} f_{\mathrm{st}}[m],\quad
  \phi[n]=\theta[n]+\arg\Big(\overline{a\,e^{-j\theta}}\,[n]\Big),
\end{equation}
where the bar is a 1\,s moving average and the argument is unwrapped. The correction keeps $\phi$ locked to the actual foot strikes when the cadence drifts.

\subsection{Cancellation Locked to the Gait Phase}
The gait artifact repeats every stride, so its components sit at multiples of half the step rate. We build references at $k\in\{\tfrac12,1,\tfrac32,2\}$ times the gait phase and use them in an LMS canceller~\cite{widrow1975anc} on the PPG $d[n]$, which is bandpass filtered between 0.5 and 4\,Hz and scaled to unit variance:
\begin{align}
  \mathbf{r}_k[n]&=\big[\cos k\phi[n],\ \sin k\phi[n]\big]^{\top},\nonumber\\
  e[n]&=d[n]-\textstyle\sum_k \mathbf{w}_k^{\top}[n]\,\mathbf{r}_k[n],\\
  \mathbf{w}_k[n+1]&=\mathbf{w}_k[n]+\mu_k\, e[n]\,\mathbf{r}_k[n].\nonumber
\end{align}
During gait the cleaned signal is $e[n]$. Outside gait the PPG passes unchanged and the weights are reset.

Two properties matter here. The weights learn the amplitude and phase of each artifact component from the PPG itself, so it does not matter that the arm swing is weak in the acceleration. And each harmonic has its own step size, which sets the width of its adaptive notch at roughly $\mu_k f_s/2\pi$~\cite{glover1977sinusoidal}. For the arm swing ($k=\tfrac12$) we use $\mu=0.08$, a notch about 19\bpm{} wide, because this is the strongest optical line and the heart rate is never near half the step rate during gait. For the step line ($k=1$) we use $\mu=0.005$, a notch only about 1.2\bpm{} wide, so that a heartbeat a few BPM away survives. The two higher harmonics use $\mu=0.02$, about 4.8\bpm{}. The canceller costs 16 multiply and accumulate operations per sample.

\subsection{Emission and Tracking with an Exercise Prior}
Every second, at the centre of the WFPV window, we take a 12\,s Hann spectrum of the cleaned and standardized PPG (2048 point FFT) and interpolate it onto a grid $g_k$ from 40 to 220\bpm{} in steps of 1\bpm{} (181 states). A soft low cut $1/(1+(48/f)^8)$, with $f$ in BPM, suppresses respiration and baseline wander, and the result $P(g)$ is scaled to a maximum of one. After cancellation the remaining clutter is broad while the heartbeat is a narrow line, so during gait the emission is the contrast of $P$ against its running median $B$ over $\pm15$\bpm{}:
\begin{equation}
\begin{gathered}
  E=\sqrt{\hat{c}_{\mathrm{sub}}\,\hat{c}_{\mathrm{rat}}},\\
  c_{\mathrm{sub}}=\max(P-B,0),\qquad c_{\mathrm{rat}}=\max(P/B-1,0),
\end{gathered}
\end{equation}
where the hat denotes scaling to a maximum of one. Outside gait the emission is simply $E=P$.

A causal HMM forward filter~\cite{rabiner1989hmm} tracks HR on the grid with one step per second:
\begin{equation}\label{eq:hmm}
  \hat{b}_t=(1-\varepsilon)\,(b_{t-1}*K)+\frac{\varepsilon}{181},\qquad
  b_t\propto \hat{b}_t\odot\big(E_t+0.02\big),
\end{equation}
where $*$ is convolution over the grid, $K$ is the transition kernel and $\varepsilon$ allows a jump to any state. The floor of 0.02 keeps a briefly missing line from wiping out the belief. Outside gait $K(\delta)\propto\exp(-|\delta|/2)$, where $\delta$ is the change in BPM per second, and $\varepsilon=10^{-3}$. During gait the kernel encodes what we know about exercise: while a person keeps moving at a steady cadence, HR climbs or holds and drops only slowly. We therefore use
\begin{equation}
  K_{\mathrm{gait}}(\delta)\propto
  \begin{cases}\exp(-\delta/3), & \delta\ge 0,\\ \exp(\delta/0.7), & \delta<0,\end{cases}
\end{equation}
with $\varepsilon=10^{-5}$. Both kernels are normalized over $\pm60$\bpm{}. This prior keeps the track from sliding down into residual clutter or into the arm swing band. The belief starts uniform and is never reset.

\subsection{Integration, Confidence and Reporting Rule}
The gait module is called once per window, after the phase vocoder and before jump damping and smoothing. If gait is detected, the HMM is updated with the contrast emission and the gait kernel, and its most probable state replaces the WFPV estimate. Otherwise the HMM is updated with the plain spectrum and the symmetric kernel, and the WFPV estimate is kept. Either way the value enters the WFPV tracking history, so when the person stops walking, WFPV resumes from the heart rate the HMM was following instead of from a gait line. With the module switched off, the code path is exactly WFPV.

The confidence is the posterior probability that the final estimate lies within 5\bpm{} of the true HR:
\begin{equation}\label{eq:conf}
  c_t=\sum_{k:\,|g_k-\widehat{g}_t|\le 5} b_t(g_k),
\end{equation}
where $\widehat{g}_t$ is the grid point nearest to $\widehat{h}_t$. Note that the sum is centred on the value we report, not on the HMM's own peak. At rest the HMM does not set the output, so $c_t$ also measures whether two different trackers agree. When WFPV settles on a harmonic and the HMM does not, little mass lies near the WFPV value and the confidence is low.

The final model, \wga{}, reports an estimate only if it passes the rejection gate and $c_t\ge0.5$. We fixed the threshold at 0.5 before computing any evaluation result and used it unchanged on every dataset. The gate is good at catching fast jumps, while the confidence is meant to catch the slow, smooth locks on a wrong line that the gate cannot see.

\section{Experimental Setup}\label{sec:setup}

\subsection{Datasets}
\emph{GalaxyPPG}~\cite{park2025galaxyppg} contains 24 healthy adults (12 women, mean age 23.3 years) who wore a Samsung Galaxy Watch~5, an Empatica E4 and a Polar H10 chest strap for about one hour. The protocol covered seated rest and meditation, stress and cognitive tasks, typing on a keyboard and a phone, standing, and two minutes each of treadmill walking (4 to 6\,km/h), jogging (6 to 8\,km/h) and running (8 to 10\,km/h). One participant has no watch data, leaving 23. We used the watch's green PPG and accelerometer at 25\,Hz. The chest strap clock was aligned to the watch by cross correlating chest and wrist motion envelopes. The reference HR came from the ECG: R peaks were detected with NeuroKit2~\cite{makowski2021neurokit2}, implausible RR intervals were removed, and HR was averaged over 8\,s around each second. Seconds where this reference and the chest strap's own HR disagreed by more than 15\bpm{} were excluded. Participants P02 to P12 were used for design and P13 to P24 were kept aside for testing, giving 12.0\,h of test data. The watch's own HR stream is part of the dataset, and we used it wherever the watch marked it valid. It was not recorded for two design participants.

\emph{PPG-DaLiA}~\cite{reiss2019deepppg} contains 15 participants recorded for about 2.5\,h each with an Empatica E4 during eight daily activities (sitting, stairs, table soccer, cycling, driving, lunch, walking and office work), with an ECG reference on 8\,s windows every 2\,s (64{,}697 windows). Walking and stairs are its only rhythmic gait.

\emph{IEEE SPC 2015}~\cite{zhang2015troika,zhang2015joss} contains 12 training recordings of treadmill walking and running and 10 test recordings of forearm and upper arm exercise, with ECG reference on 8\,s windows every 2\,s. We used the copy in the Monash regression archive~\cite{tan2021tser}, rejoined the windows into continuous recordings and averaged the two PPG channels. All signals were resampled to 25\,Hz.

\subsection{Design Protocol}
We designed the \emph{main setting} on GalaxyPPG P02 to P12, with treadmill gait as the target, and froze it together with the threshold of 0.5 before processing the test participants, PPG-DaLiA or the SPC data. It is used unchanged on GalaxyPPG and on both SPC sets, which were never used for design or tuning. PPG-DaLiA has long stretches of low resting HR, some below the 60\bpm{} lower limit of the WFPV search. For this dataset we therefore also selected a setting by threefold cross validation across participants, over 36 combinations of the prefilter cutoff, the HR lower limit, the gait threshold and the gait kernel. The objective was the MAE over all windows of the training participants, so neither the gate nor the threshold was tuned. All three folds picked the same setting (lower limit 40\bpm{}, gait threshold 0.3\,m/s$^2$, kernel scales 2.0 and 1.5\bpm{}/s). PPG-DaLiA results use this setting.

\subsection{Our Variants and Other Methods}
To show what each part contributes, we also ran variants of our own method. \emph{WFPV} is \wga{} with the gait module switched off; it shares the preprocessing, search range, smoothing and gate, so any difference between the two comes from the gait module. It was not tuned on the SPC data, so its errors differ from those published for WFPV. \emph{\whmm{}} is an alternative design we built, a single HMM on the WFPV Wiener spectrum with its own confidence threshold (0.895), designed on seven PPG-DaLiA participants. Each variant is run without rejection and with its own rejection. All variants appear in Table~\ref{tab:variants} only, and every other comparison uses the final model.

\emph{Device HR.} For GalaxyPPG we used the HR computed by the Galaxy Watch~5 at the seconds it was available. For PPG-DaLiA we used the HR computed by the Empatica E4 (its 1\,Hz \texttt{HR.csv} output), placed on the dataset time axis by matching the E4 raw PPG to the dataset PPG sample by sample; each reference window takes the E4 value at its centre. The E4 output lags the ECG, and its error is smallest when it is shifted 41\,s earlier. We report the E4 at its own timestamps and, as an optimistic bound, with this shift.

\emph{Published methods} are compared through the values reported in their papers.

\subsection{Metrics and Statistics}
For each participant (or SPC recording) we computed the MAE over the reported windows and the share of reference windows reported. We give the mean $\pm$ SD of the per participant MAE, as is usual for these datasets, always together with the mean share reported. A method can lower its MAE just by reporting less, so for the device comparison we add two measures. \emph{Correct} is the share of reported values that lie within 10\bpm{} of the ECG, that is, how often a value shown to the user can be trusted. \emph{Useful} is the share of all reference windows that received a value within 10\bpm{} of the ECG; withheld windows count as failures here. For the confidence we computed the AUROC for separating errors above 10\bpm{} and the expected calibration error (ECE) over ten bins, reading $c_t$ as the probability that the error is at most 5\bpm{}~\cite{naeini2015ece,guo2017calibration}.

Methods were compared per participant with the two sided Wilcoxon signed rank test~\cite{wilcoxon1945}, and we give the number of participants who improved. The main hypothesis, that the confidence lowers the error relative to the gate alone, was tested in four cohorts with Holm correction~\cite{holm1979}. Confidence intervals are 95\% bootstrap intervals over participants with 10{,}000 resamples~\cite{efron1993bootstrap}.

\section{Results}\label{sec:results}

\subsection{The Final Model and Its Variants}
Table~\ref{tab:variants} lists all our variants on the four test cohorts. Among them, \wga{} with both the gate and the confidence gave the lowest error on GalaxyPPG, PPG-DaLiA and the SPC test set, and this is the final model used in every comparison that follows. It reached \pmv{2.19}{1.10}\bpm{} on the GalaxyPPG test participants (95\% CI 1.64 to 2.81) while reporting 81\% of windows, \pmv{5.06}{2.35}\bpm{} on PPG-DaLiA (3.98 to 6.28; 67\% reported), and \pmv{2.05}{1.05} and \pmv{2.47}{0.70}\bpm{} on the SPC training and test sets (94\% and 63\% reported). Pooled over the reported windows, the correlation with the ECG was 0.940, 0.889, 0.990 and 0.987, and the bias was $-0.38$, $-1.93$, $+1.74$ and $+1.66$\bpm{}. Over all 23 GalaxyPPG participants the error was \pmv{2.02}{0.93}\bpm{}, only slightly lower than on the test participants alone, so the design participants did not fit much better than unseen ones. On a single CPU core in Python, \wga{} processed one hour of signal in 0.9 to 1.2\,s.

\begin{table*}[!t]
\caption{Our Final Model and Its Variants: MAE in BPM, Mean $\pm$ SD over Participants, with the Share of Windows Reported in Parentheses}
\label{tab:variants}
\centering\footnotesize
\setlength{\tabcolsep}{3.5pt}
\begin{tabular}{@{}l l l cccc@{}}
\toprule
Variant & Gait module & Rejection & GalaxyPPG test (12) & PPG-DaLiA (15) & IEEE SPC training (12) & IEEE SPC test (10)\\
\midrule
WFPV & no & none & \pmv{7.64}{3.88} (100\%) & \pmv{11.32}{4.42} (100\%) & \pmv{1.59}{1.27} (100\%) & \pmv{8.16}{8.93} (100\%)\\
WFPV & no & gate & \pmv{5.84}{3.18} (87\%) & \pmv{7.97}{3.25} (69\%) & \pmv{1.49}{1.15} (99\%) & \pmv{6.98}{8.49} (84\%)\\
\midrule
\whmm{}$^a$ & single HMM & none & \pmv{7.19}{4.74} (100\%) & \pmv{7.75}{2.86} (100\%) & \pmv{2.21}{0.75} (100\%) & \pmv{6.28}{4.53} (100\%)\\
\whmm{}$^a$ & single HMM & confidence & \pmv{5.20}{3.91} (79\%) & \pmv{6.02}{2.72} (71\%) & \pmv{1.93}{0.49} (93\%) & \pmv{3.78}{2.69} (76\%)\\
\midrule
\wga{} & yes & none & \pmv{4.88}{2.79} (100\%) & \pmv{8.91}{3.65} (100\%) & \pmv{3.20}{2.40} (100\%) & \pmv{9.06}{5.81} (100\%)\\
\wga{} & yes & gate & \pmv{2.68}{1.45} (86\%) & \pmv{5.81}{2.37} (72\%) & \pmv{2.11}{1.08} (97\%) & \pmv{3.06}{1.53} (69\%)\\
\textbf{\wga{}, final model} & \textbf{yes} & \textbf{gate and confidence} & \textbf{\pmv{2.19}{1.10} (81\%)} & \textbf{\pmv{5.06}{2.35} (67\%)} & \textbf{\pmv{2.05}{1.05} (94\%)} & \textbf{\pmv{2.47}{0.70} (63\%)}\\
\bottomrule
\end{tabular}
\\[3pt]
\parbox{\textwidth}{\footnotesize Gate: WFPV rejection gate. Confidence: posterior confidence of at least 0.5 for \wga{} and at least 0.895 for \whmm{}. The number of participants or recordings is given after each cohort. On PPG-DaLiA, \wga{} uses the setting chosen by cross validation (with the main setting, the final model gives \pmv{5.02}{2.23}\bpm{} at 63\%); everywhere else it uses the main setting designed on GalaxyPPG P02 to P12. $^a$Designed on seven of the 15 PPG-DaLiA participants.}
\end{table*}

Two results in Table~\ref{tab:variants} deserve a comment. On the SPC training set, WFPV with the gate alone was more accurate than the final model (1.49 vs.\ 2.05\bpm{}). These are short, clean treadmill recordings that WFPV already tracks well, and handing control to the HMM there introduced a positive bias of about 2.6\bpm{} over all windows. And \whmm{} was more accurate than \wga{} without rejection on PPG-DaLiA and the SPC test set, but once each used its own rejection, the final model was more accurate on PPG-DaLiA (13 of 15 participants, $p=0.01$) and GalaxyPPG (12 of 12, $p<0.001$), and \whmm{} failed on the treadmill, where a single tracker with a symmetric kernel drifted towards the step rate. We return to both points at the end of this section.

\subsection{\wga{} Against the Galaxy Watch}
\begin{figure*}[!t]
\centering
\includegraphics[width=0.84\textwidth]{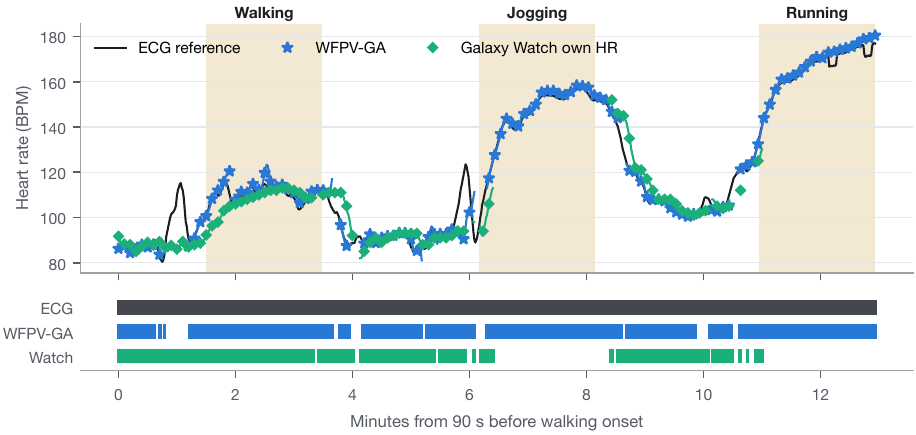}
\caption{Treadmill block of test participant P24: ECG reference (black line), \wga{} (stars) and the Galaxy Watch's own HR (diamonds). The bars below show the seconds in which each source reported a value; gaps in \wga{} are seconds it withheld. P24 was chosen because it shows the behaviour clearly and is among the better test participants; group results are in Fig.~\ref{fig:speed} and Table~\ref{tab:watch}.}
\label{fig:p24}
\end{figure*}

GalaxyPPG lets us compare \wga{} with the HR the Galaxy Watch~5 computes from the same sensor. Fig.~\ref{fig:p24} shows a treadmill block from one test participant. The watch follows the ECG well while walking, but it stops reporting soon after jogging begins and gives almost nothing while running. \wga{} follows the rise from about 100 to 175\bpm{} through all three speeds and reports 93\% to 100\% of the seconds in each.

\begin{table*}[!t]
\caption{\wga{} Against the Galaxy Watch's Own Heart Rate by Activity, 12 GalaxyPPG Test Participants}
\label{tab:watch}
\centering\footnotesize
\setlength{\tabcolsep}{4pt}
\begin{tabular}{@{}l r ccc ccc ccc@{}}
\toprule
 & & \multicolumn{3}{c}{\wga{}} & \multicolumn{3}{c}{Galaxy Watch own HR} & \multicolumn{3}{c}{Seconds where both report}\\
\cmidrule(lr){3-5}\cmidrule(lr){6-8}\cmidrule(lr){9-11}
Activity & Time & MAE (BPM) & Rep. & Useful & MAE (BPM) & Rep. & Useful & \wga{} & Watch & \wga{} better\\
\midrule
\multicolumn{11}{@{}l}{\emph{Outside the treadmill}}\\
Rest & 47\% & \textbf{\pmv{1.20}{0.68}} & 87\% & 86\% & \pmv{3.07}{1.05} & 96\% & 91\% & \textbf{1.14} & 2.70 & 12 of 12\\
Stress and cognitive tasks & 17\% & \textbf{\pmv{1.45}{0.97}} & 85\% & 83\% & \pmv{3.10}{1.14} & 92\% & 88\% & \textbf{1.32} & 2.78 & 12 of 12\\
Typing & 10\% & \textbf{\pmv{1.73}{1.10}} & 75\% & 72\% & \pmv{3.68}{2.18} & 88\% & 80\% & \textbf{1.39} & 2.87 & 11 of 12\\
Standing & 5\% & \textbf{\pmv{1.10}{0.70}} & 78\% & 78\% & \pmv{3.70}{2.56} & 87\% & 81\% & \textbf{0.95} & 3.37 & 12 of 12\\
Between sessions & 13\% & \textbf{\pmv{4.91}{3.95}} & 65\% & 59\% & \pmv{6.27}{3.21} & 86\% & 71\% & \textbf{3.88} & 5.34 & 10 of 12\\
All outside the treadmill & 91\% & \textbf{\pmv{1.58}{0.73}} & 81\% & 80\% & \pmv{3.54}{1.19} & 92\% & 86\% & \textbf{1.43} & 2.97 & 12 of 12\\
\midrule
\multicolumn{11}{@{}l}{\emph{Treadmill (by speed in Fig.~\ref{fig:speed})}}\\
Walking, jogging and running & 9\% & \textbf{\pmv{9.21}{8.06}} & \textbf{81\%} & \textbf{66\%} & \pmv{12.57}{14.21} & 37\% & 26\% & \textbf{8.75} & 12.37 & 7 of 12\\
\midrule
Whole protocol & 100\% & \textbf{\pmv{2.19}{1.10}} & 81\% & 78\% & \pmv{3.79}{1.36} & 87\% & 80\% & \textbf{1.68} & 3.22 & 12 of 12\\
\bottomrule
\end{tabular}
\\[3pt]
\parbox{\textwidth}{\footnotesize Mean over participants ($\pm$ SD for the MAE). Time: share of the labelled test seconds. Rep.: share of seconds reported. Useful: share of all seconds that received a value within 10\bpm{} of the ECG. Seconds where both report: MAE of each on the seconds where both gave a value, and the number of participants for whom \wga{} had the lower error (Wilcoxon signed rank test: 12 of 12, $p<0.001$; 11 of 12, $p=0.001$; 10 of 12, $p=0.005$; 7 of 12, $p=0.47$).}
\end{table*}

\begin{figure*}[!t]
\centering
\includegraphics[width=0.88\textwidth]{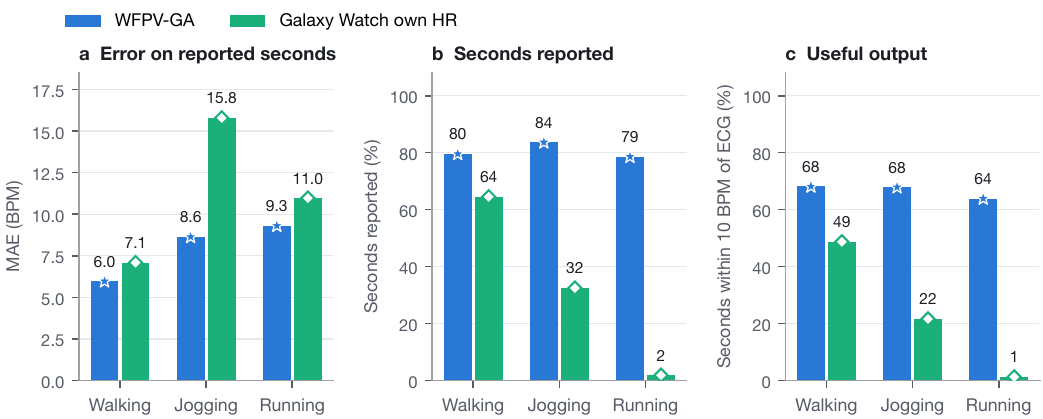}
\caption{\wga{} against the Galaxy Watch's own HR during treadmill walking (4 to 6\,km/h), jogging (6 to 8\,km/h) and running (8 to 10\,km/h), seconds pooled over the 12 GalaxyPPG test participants. (a) MAE on the seconds each reported. (b) Share of seconds reported. (c) Useful output, the share of all seconds that received a value within 10\bpm{} of the ECG. The watch's running MAE rests on the 22 of 1{,}213 running seconds it reported.}
\label{fig:speed}
\end{figure*}

\emph{Treadmill.} The treadmill is where the two differ most (Fig.~\ref{fig:speed}). Pooled over the 12 test participants, the watch reported a value in 64\% of walking seconds, 32\% of jogging seconds and only 22 of 1{,}213 running seconds (2\%). It therefore gave a value within 10\bpm{} of the ECG in 49\%, 22\% and 1\% of the seconds at the three speeds. \wga{} reported 79\% to 84\% of the seconds at every speed and gave a useful value in 64\% to 68\% of them, while its error on the seconds it reported was also lower at every speed: 6.0 against 7.1\bpm{} while walking, 8.6 against 15.8\bpm{} while jogging and 9.3 against 11.0\bpm{} while running, although the watch's running value rests on very few seconds. Per participant, \wga{} delivered more useful output than the watch over the treadmill as a whole for all 12 test participants (66\% vs.\ 26\%, $p<0.001$), for 10 of 12 while jogging ($p=0.003$) and for 11 of 12 while running ($p=0.001$), and over the treadmill for all nine design participants with watch data as well. On the treadmill seconds where both did report, \wga{} was more accurate on average (8.75 vs.\ 12.37\bpm{}) but not for every participant (7 of 12), so on the treadmill its advantage comes mainly from giving correct values where the watch gives none.

\emph{Outside the treadmill.} Table~\ref{tab:watch} gives the comparison per participant for every other part of the protocol. Here the watch reported more often (92\% vs.\ 81\% of seconds), but \wga{} was more accurate in every activity, with errors of 1.10 to 1.73\bpm{} in the seated and standing tasks against 3.07 to 3.70\bpm{} for the watch. The most direct comparison is on the seconds where both gave a value, since it removes any effect of what each one chose to withhold. On those seconds \wga{} had the lower error for all 12 participants at rest, during the stress and cognitive tasks and while standing, for 11 while typing and for 10 between sessions. Over the whole protocol the shared seconds cover 74\% of the time, and \wga{} had an error of 1.68\bpm{} against 3.22\bpm{} for the watch, lower for all 12 test participants ($p<0.001$). Over all 21 participants with watch data the result was the same, 1.69 against 3.27\bpm{}, lower for all 21 ($p<10^{-6}$). Of all the values each one reported during the protocol, 96\% of those from \wga{} and 92\% of those from the watch were within 10\bpm{} of the ECG. The one measure on which the watch came out ahead was the useful output outside the treadmill (86\% vs.\ 80\%), because it reports more seconds there, at more than twice the error.

\subsection{\wga{} Against the Empatica E4}
On PPG-DaLiA, \wga{} reported 67\% of the windows with an error of 5.06\bpm{} (Table~\ref{tab:e4}). On exactly the same windows, the E4's own HR had an error of 9.14\bpm{}. \wga{} was more accurate for 14 of 15 participants, by 4.07\bpm{} on average (95\% CI 2.59 to 5.77, $p<0.001$). Even after we removed the E4's delay with the 41\,s shift, a choice that uses the reference and favours the E4, its error on these windows was 7.47\bpm{}, still worse for 13 of 15 participants ($p=0.002$). \wga{} was more accurate than the E4 on the same windows in every activity except table soccer, with the largest gain during stairs (14.3 vs.\ 27.5\bpm{}), where the gait module is active. The E4 reports every window, so it delivered a value within 10\bpm{} in more windows overall (69\% vs.\ 60\%). The difference lies in how far its values can be trusted: 88\% of the values \wga{} reported were within 10\bpm{} of the ECG, against 69\% of the E4 values, and this held for all 15 participants ($p<0.001$).

\begin{table}[!t]
\caption{\wga{} Against the Empatica E4's Own Heart Rate, PPG-DaLiA (15 Participants)}
\label{tab:e4}
\centering\footnotesize
\setlength{\tabcolsep}{2.5pt}
\begin{tabularx}{\columnwidth}{@{}X r c r r@{}}
\toprule
Method & Rep. & MAE (BPM) & Correct & Useful\\
\midrule
\textbf{\wga{}} & 67\% & \textbf{\pmv{5.06}{2.35}} & \textbf{88\%} & 60\%\\
Empatica E4 own HR & 100\% & \pmv{9.65}{3.23} & 69\% & 69\%\\
Empatica E4 own HR, shifted 41\,s$^\ast$ & 100\% & \pmv{8.28}{3.38} & 77\% & 76\%\\
\midrule
\multicolumn{5}{@{}l}{\emph{On the windows reported by \wga{}}}\\
Empatica E4 own HR & 67\% & \pmv{9.14}{3.34} & 72\% & 49\%\\
Empatica E4 own HR, shifted 41\,s$^\ast$ & 67\% & \pmv{7.47}{3.16} & 81\% & 55\%\\
\bottomrule
\end{tabularx}
\\[3pt]
\parbox{\columnwidth}{\footnotesize Rep.: share of windows reported. Correct: share of reported values within 10\bpm{} of the ECG. Useful: share of all windows that received a value within 10\bpm{} of the ECG. $^\ast$The shift was chosen with the reference and is an optimistic bound for the E4.}
\end{table}

\subsection{Comparison with Published Methods}\label{sec:res_lit}
Table~\ref{tab:literature} compares \wga{} with published results on PPG-DaLiA and the SPC data. Published methods report every window except KID-PPG, which keeps 84\% of them, while \wga{} reports between 63\% and 94\% depending on the dataset. The comparison therefore favours \wga{} where it withholds many windows, and readers should keep the share reported in mind. The published signal processing methods also chose their parameters on the SPC data, while \wga{} never saw them.

\begin{table*}[!t]
\caption{\wga{} Against Published Results: MAE in BPM, with the Share of Windows Reported}
\label{tab:literature}
\centering\footnotesize
\setlength{\tabcolsep}{4pt}
\begin{tabular}{@{}l l l cc cc cc@{}}
\toprule
 & & & \multicolumn{2}{c}{PPG-DaLiA} & \multicolumn{2}{c}{IEEE SPC training} & \multicolumn{2}{c}{IEEE SPC test}\\
\cmidrule(lr){4-5}\cmidrule(lr){6-7}\cmidrule(lr){8-9}
Method & Type & Parameters & MAE & Reported & MAE & Reported & MAE & Reported\\
\midrule
\textbf{\wga{} (ours)} & SP & one setting & \textbf{\pmv{5.06}{2.35}} & 67\% & \textbf{\pmv{2.05}{1.05}} & 94\% & \textbf{\pmv{2.47}{0.70}} & 63\%\\
\midrule
WFPV, published~\cite{temko2017wfpv} & SP & tuned on SPC & \pmv{10.7}{3.8}$^a$ & 100\% & 1.02 & 100\% & 2.95 & 100\%\\
SpaMaPlus~\cite{reiss2019deepppg} & SP & cross validated & \pmv{11.06}{4.8} & 100\% & \pmv{4.25}{5.9} & 100\% & \pmv{12.31}{15.5} & 100\%\\
CurToSS~\cite{zhou2020curtoss} & SP & tuned on data & \pmv{5.04}{2.81} & 100\% & 2.2 & 100\% & 4.5 & 100\%\\
TAPIR~\cite{huang2020tapir} & SP & tuned on data & \pmv{4.57}{1.44} & 100\% & \pmv{2.5}{1.2} & 100\% & \pmv{5.9}{3.5} & 100\%\\
Crepaldi \emph{et al.}~\cite{crepaldi2025stability} & SP & one setting & \pmv{6.2}{2.0} & 100\% & \pmv{6.5}{3.6} & 100\% & \pmv{10.8}{9.6} & 100\%\\
\midrule
Deep PPG~\cite{reiss2019deepppg} & DL & LOSO & \pmv{7.65}{4.2} & 100\% & \pmv{4.0}{5.4} & 100\% & \pmv{16.51}{16.1} & 100\%\\
MH Conv-LSTM~\cite{wilkosz2021mhconvlstm} & DL & LOSO & \pmv{6.28}{3.5} & 100\% & & & & \\
Q-PPG~\cite{burrello2021qppg} & DL & 4 folds & 4.36 & 100\% & & & & \\
PULSE~\cite{kasnesis2022pulse} & DL & 4 folds & 4.03 & 100\% & & & & \\
BeliefPPG~\cite{bieri2023beliefppg} & DL & LOSO & \pmv{3.57}{1.4} & 100\% & \pmv{1.75}{0.8} & 100\% & \pmv{3.78}{2.2} & 100\%\\
EnhancePPG~\cite{benfenati2025enhanceppg} & DL & 4 folds & 3.54 & 100\% & & & & \\
KID-PPG~\cite{kechris2024kidppg} & DL & LOSO & \pmv{2.85}{1.07} & 84\% & & & & \\
\bottomrule
\end{tabular}
\\[3pt]
\parbox{\textwidth}{\footnotesize MAE as published (mean, $\pm$ SD where available). SP: signal processing. DL: deep learning. LOSO: each participant left out in turn. 4 folds: fourfold cross validation across participants. Empty cells: not reported. $^a$Public WFPV code run on PPG-DaLiA by Huang and Selvaraj~\cite{huang2020tapir}; the other WFPV values are Temko's own. KID-PPG gives \pmv{3.70}{2.09}\bpm{} on all windows.}
\end{table*}

On PPG-DaLiA, the 5.06\bpm{} of \wga{} is lower than the errors of WFPV, SpaMaPlus, Deep PPG, MH Conv-LSTM and the method of Crepaldi \emph{et al.}, about equal to CurToSS, and higher than TAPIR and the recent deep learning models (2.85 to 4.36\bpm{}). Without any rejection its error would be 8.91\bpm{} (Table~\ref{tab:variants}), so the deep learning models remain clearly more accurate on this dataset. On the SPC training set, \wga{} (2.05\bpm{}, 94\% reported) was more accurate than CurToSS, TAPIR, Deep PPG, SpaMaPlus and Crepaldi \emph{et al.}, and less accurate than the published WFPV and BeliefPPG. On the SPC test set its 2.47\bpm{} was the lowest error in the table, but at 63\% of windows reported, against 100\% for every other method.

\subsection{Why It Works: The Gait Module and the Confidence}\label{sec:why}
\emph{The gait module.} Comparing WFPV and \wga{} with the same gate shows what the gait module adds. On the GalaxyPPG treadmill the gated error fell from \pmv{40.18}{25.91} to \pmv{9.42}{7.95}\bpm{}, lower for 10 of 12 test participants ($p=0.005$), and the useful output rose from 33\% to 67\% ($p=0.003$). Per participant, the error fell from 20.0 to 7.9\bpm{} while walking, from 43.6 to 12.3\bpm{} while jogging and from 57.6 to 14.4\bpm{} while running. The module also helped outside the treadmill (2.83 to 2.13\bpm{}, $p=0.009$), because WFPV restarts after each walk from the heart rate rather than from a gait line. Of the two test participants it did not help on the treadmill, one (P15) has an ECG reference that is doubtful during jogging and running. The hardest participant, P23, whose HR jumped within seconds above a cadence near 160 steps/min, still dropped from 76.0 to 30.2\bpm{}, although about half of those seconds were withheld. On PPG-DaLiA the module lowered the gated error during stairs from 24.7 to 14.2\bpm{} and during walking from 13.4 to 9.2\bpm{}, while reporting more windows. \whmm{}, which tracks HR with an HMM but has no cancellation and no exercise prior, failed on the treadmill (27.8\bpm{} without rejection, against 13.2\bpm{} for \wga{}), so the gain during gait comes from the gait module rather than from the HMM as such.

\begin{figure*}[!t]
\centering
\includegraphics[width=0.9\textwidth]{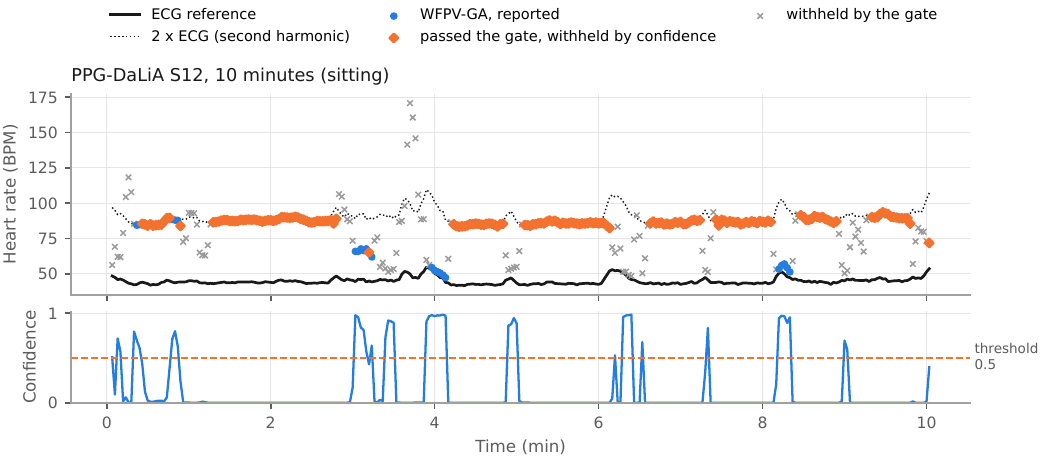}
\caption{PPG-DaLiA participant S12, ten minutes of sitting. The estimate locks onto the second harmonic and changes slowly, so the gate passes it (orange diamonds), but the confidence (bottom) stays near zero and \wga{} withholds it. Blue: estimates that pass both checks. Grey crosses: estimates withheld by the gate. The stretch was selected automatically as the ten minutes outside gait with the most gated estimates more than 15\bpm{} from the reference and below the confidence threshold.}
\label{fig:example}
\end{figure*}

\emph{The confidence.} Adding the confidence to the gate lowered the error in every cohort (Table~\ref{tab:variants}). On PPG-DaLiA the per participant MAE fell by 0.74\bpm{} (95\% CI 0.42 to 1.13) and fell for all 15 participants (Holm corrected $p<0.001$). On the GalaxyPPG test participants it fell by 0.49\bpm{} (0.28 to 0.75) for all 12 ($p=0.001$). On the SPC data the change went the same way but was not significant (training $-0.07$\bpm{}, 8 of 12, $p=0.10$; test $-0.60$\bpm{}, 6 of 10, $p=0.19$). The confidence does not replace the gate. Choosing the same number of windows by confidence alone gave a higher error than the gate in every cohort, for example 3.12 against 2.68\bpm{} on GalaxyPPG. The two checks catch different errors. During gait they mostly agree, and the confidence added almost nothing on the treadmill (9.42 vs.\ 9.21\bpm{}). At rest the confidence does most of the work. While sitting in PPG-DaLiA the gated error fell from 6.31 to 2.77\bpm{}, and on GalaxyPPG it fell from 1.64 to 1.24\bpm{} at rest and from 2.42 to 1.51\bpm{} during the stress tasks. Fig.~\ref{fig:example} shows why. During ten minutes of sitting, WFPV settles on twice the true heart rate. It changes slowly, so the gate lets it through, but the HMM tracking in parallel puts almost no probability there and the confidence withholds it.

\begin{figure}[!t]
\centering
\includegraphics[width=\columnwidth]{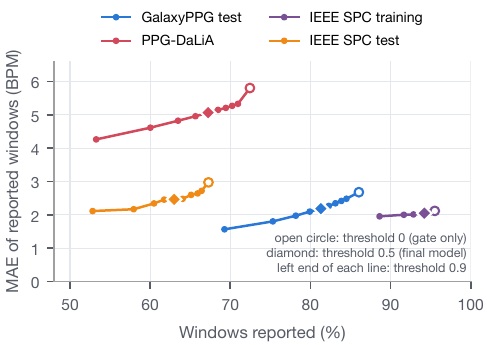}
\caption{Error against the share of windows reported as the confidence threshold rises from 0 to 0.9 in steps of 0.1, with the gate always applied. The open circle (threshold 0) is the gate alone, and the diamond is the final model.}
\label{fig:threshold}
\end{figure}

\emph{The threshold.} The threshold of 0.5 is an operating point, not a tuned constant. Fig.~\ref{fig:threshold} shows that raising it lowers the error steadily on every cohort at the cost of reporting fewer windows. At 0.9, for example, the error falls to 1.56\bpm{} on GalaxyPPG and 4.26\bpm{} on PPG-DaLiA, with 69\% and 53\% of windows reported. A user who prefers fewer but more accurate values can simply raise it.

\emph{Quality of the confidence.} The confidence ranked errors well everywhere, with an AUROC of 0.79 on PPG-DaLiA, 0.82 and 0.83 on the SPC sets and 0.86 on GalaxyPPG. Its calibration depended on the data. On GalaxyPPG and the SPC training set the mean confidence was within 0.03 of the observed share of windows within 5\bpm{} (ECE 0.04 and 0.03). On PPG-DaLiA and the SPC test set it was overconfident (0.74 against 0.64 observed on PPG-DaLiA; ECE 0.15 and 0.11), which we attribute mainly to arm motion that is not gait.

\section{Discussion}\label{sec:discussion}
Wrist PPG estimators fail in two different ways, and the two parts of \wga{} address one each. During gait the typical error is a lock on a gait line a few BPM from the heart rate. The accelerometer spectrum cannot remove that line selectively, because the arm swing is weak in the acceleration and the step line is too close to the heartbeat. Cancelling by gait phase removes these lines from the PPG itself, with notches narrow enough to spare a nearby heartbeat, and the exercise prior keeps the track from drifting into what is left. At rest the typical error is a smooth lock on a harmonic. Such a track passes any check on the rate of change, but the parallel tracker puts little probability on it and the confidence withholds it. This is also why neither check is enough on its own.

The comparison with the devices is, in our view, the most practical result. The Galaxy Watch and the E4 run proprietary algorithms that we cannot inspect. Yet on the seconds and windows where both reported a value, \wga{} was more accurate for every GalaxyPPG participant with watch data and for 14 of 15 PPG-DaLiA participants, and a larger share of its values could be trusted. On the treadmill the watch largely stopped reporting, while \wga{} kept giving useful values. The devices report more often at rest, and a product would have to decide how much coverage it is willing to give up. Our threshold makes that decision explicit and adjustable, whereas neither device tells the user when its value is unreliable.

Recent deep learning models are more accurate than \wga{} on PPG-DaLiA, and we do not claim otherwise. \wga{} is complementary to them. It needs no training data, so one setting designed on 11 participants of one device transferred to two other devices. Its parameters have a physical meaning, it runs in about one second of CPU time per hour of signal, and it reports how much it trusts each value. The confidence ranked errors well on all three devices, which is what the reporting rule needs. Its calibration was good on GalaxyPPG and the SPC training set but optimistic on PPG-DaLiA and the SPC test set, so we would not use it as a calibrated probability on a new device without a few labelled minutes for recalibration.

The study has limitations. The gait module made clean treadmill recordings worse on the SPC training set; engaging it only when the WFPV spectral evidence is weak should remove this cost. Vigorous arm motion that is not gait, such as table soccer or cycling, remains unsolved. The GalaxyPPG treadmill reference is less certain than the rest, since in 8 of 69 treadmill sessions the ECG HR and the chest strap's own HR differed by 14 to 47\bpm{} on average; we removed the seconds with large disagreement, but some error remains. The cohorts are small, young and healthy, and skin tone was not reported, so we relied on paired tests and bootstrap intervals, and the SPC test results with 10 recordings are weak evidence in either direction. Finally, our implementation uses zero phase filters and centred windows, so an embedded version with causal filters will add a few seconds of delay, and its run time on a wearable processor remains to be measured.

\section{Conclusion}\label{sec:conclusion}
\wga{} adds a gait module to a classical Wiener filter and phase vocoder estimator. The module cancels the PPG components locked to the gait phase and tracks HR with an exercise prior, and its posterior decides each second whether a value is reported. With one parameter setting designed on 11 participants and a threshold fixed in advance, the final model reached errors of 2.05 to 5.06\bpm{} on three public datasets, kept tracking through treadmill running, and was more accurate than the HR computed by the Galaxy Watch~5 and the Empatica E4 on the same seconds and windows. We think an estimator that says when not to trust it is as useful to a wearer as one with a lower average error, and \wga{} offers both without any training data.

\section*{Data and Code Availability}
PPG-DaLiA, the IEEE SPC 2015 data and GalaxyPPG are public~\cite{reiss2019deepppg,tan2021tser,park2025galaxyppg}. The implementation of \wga{} and its variants, the outputs for every window and the scripts that regenerate every table and figure are available at \url{https://github.com/mahdipirayesh/WFPV-GA}.

\bibliographystyle{IEEEtran}
\bibliography{references}

\end{document}